%% file: main.tex
\documentclass[10pt,conference]{IEEEtran}

\usepackage{cite}
\usepackage{amsmath,amssymb,amsfonts}
\usepackage{algorithmic}
\usepackage{graphicx}
\usepackage{textcomp}
\usepackage{xcolor}
\usepackage{balance}
\usepackage{graphicx}
\usepackage{subcaption}
\usepackage{booktabs}
\usepackage{hyperref}
\def\BibTeX{{\rm B\kern-.05em{\sc i\kern-.025em b}\kern-.08em
    T\kern-.1667em\lower.7ex\hbox{E}\kern-.125emX}}
\begin{document}

\title{Adaptive Test Selection and Refinement for Reinforcement Learning in Program Repair and Unit Test Generation}

\author{\IEEEauthorblockN{Hamed Taherkhani}
\IEEEauthorblockA{\textit{York University} \\
Toronto, Canada \\
hamedth@yorku.ca}
\and
\IEEEauthorblockN{2\textsuperscript{nd} Mohammad Abdollahi}
\IEEEauthorblockA{\textit{York University} \\
Toronto, Canada \\
moham98@yorku.ca}
\and
\IEEEauthorblockN{3\textsuperscript{rd} Hadi Hemmati}
\IEEEauthorblockA{\textit{York University} \\
Toronto, Canada \\
hemmati@yorku.ca}
}

\maketitle

\begin{abstract}
Reinforcement learning (RL) for software engineering tasks relies heavily on execution-based feedback, yet incomplete or poorly targeted tests can provide sparse and misleading training signals. We propose an adaptive verification approach that combines policy-conditioned test selection with refinement of tests when learning progress stalls. For repository-level program repair, the approach additionally employs a dense test-level reward that credits partial progress while penalizing regressions and excessive token consumption. We first evaluate our approach on 800 issue-resolution instances spanning 706 repositories. Across 2,071 refined tests, the mean mutation score improves from 62.4\% to 67.7\%. Our best configuration improves the SWE-bench Verified resolve rate from 27.2\% to 28.2\% compared with the RL baseline. To investigate applicability beyond program repair, we extend adaptive test selection and refinement for unit test generation. Using Qwen3-4B and 800 CodeContests training instances, we evaluate three configurations on 239 held-out problems. Unit-test validity improves from 83.7\% for the baseline to 85.7\% with test selection and 86.3\% with reward-trend refinement. These findings suggest that dynamically adapting verification feedback can benefit both program repair and unit test generation.

\end{abstract}


\input{introduction}

\input{method}

\input{results/results}
\input{conclusion}

\balance

\bibliographystyle{IEEEtran}
\bibliography{main}

\end{document}

%% file: introduction.tex
\section{Introduction}
\label{sec:introduction}

Large Language Models (LLMs) have demonstrated promising capabilities in automating software engineering tasks. Beyond conventional code generation, these capabilities extend to repository-level issue resolution and automated unit test generation. In these tasks, execution-based verification plays a central role in evaluating generated code and providing feedback for learning. However, the quality and informativeness of this feedback depend on the tests used during training. Benchmarks such as SWE-bench~\cite{jimenez2024swebench} have accelerated research in this direction. RL has further emerged as a promising approach for improving software engineering agents. SWE-RL~\cite{wei2025swerl} uses rule-based patch-similarity rewards, whereas approaches such as SWE-Master~\cite{swemaster2025} employ execution-based verification to guide policy optimization. Despite these advances, existing RL approaches face two fundamental limitations. \textbf{First, they predominantly rely on sparse binary rewards}, where a generated patch receives a reward of one only if it resolves all targeted failing tests without breaking any previously passing tests. Consequently, a patch that resolves nearly all failing tests receives the same reward as one that makes no progress. This is particularly problematic for group-based optimization algorithms such as GRPO~\cite{shao2024deepseekmath}, where groups of trajectories receiving identical rewards provide no useful learning signal. As a result, expensive agentic rollouts may contribute little to policy improvement. \textbf{Second, they generally treat test suites as fixed and reliable correctness oracles.} However, incomplete or overly restrictive tests may incorrectly accept defective patches or reject correct ones. Prior research has demonstrated that such verification errors can substantially affect reinforcement learning (RL), with an audit reporting that 28.5\% of sampled SWE-bench Verified tasks contained sufficiently weak tests to accept incorrect patches~\cite{rajan2026audit}. Although existing approaches explore reward modeling and training-data filtering, they do not adapt the tests used to calculate rewards based on the model's progress during training. Consequently, fixed test suites may provide increasingly inadequate or misleading training signals.

To address these limitations, we propose an adaptive verification method for RL that dynamically adjusts the tests used to provide training feedback. We investigate its effectiveness in two tasks: repository-level program repair and unit test generation. Our approach treats the test suite used to compute rewards as an adaptive estimator of correctness rather than a fixed test suite. It consists of three complementary components. First, a \textbf{dense, test-level reward} provides partial credit for passing targeted tests while penalizing regressions and excessive token consumption. Second, a \textbf{policy-conditioned test selection mechanism} dynamically maintains active, pooled, and cooldown tests, adapting which tests are used to calculate the training reward based on the model's performance on those tests. Third, a \textbf{test refinement mechanism} identifies tests on which the policy repeatedly fails to make progress and rewrites or decomposes them into more targeted tests. Each refinement is validated to ensure that it fails on the buggy repository and passes after applying the reference patch, reducing the risk of introducing incorrect verification signals. All three components operate on the reward side of training, without modifying the agent's prompts, tools, or interaction environment. These challenges also arise in RL for code and unit test generation. For example, CURE~\cite{cure2025} jointly optimizes coding and test-generation capabilities using execution outcomes between generated solutions and tests. Although the training setting differs from repository-level repair, the quality of verification feedback remains central to learning. This motivates investigating whether policy-conditioned test selection and refinement can also improve RL for unit test generation.

We evaluate our method by fine-tuning a 4B-parameter software engineering agent on 800 issue-resolution instances spanning 706 repositories. We compare five training configurations to investigate the effectiveness of test selection, offline refinement, and dynamic refinement. Across 2,071 refined tests, the mean mutation score increases from 62.4\% to 67.7\%, while mean line and branch coverage each improve by 1.7 percentage points. On the held-out SWE-bench Verified benchmark, our approach achieves a \textbf{28.2\% resolve rate compared with 27.2\% for the RL baseline}, while reducing median token consumption on resolved instances by 1.9\%. We further investigate the applicability of our approach to unit test generation by integrating adaptive test selection and reward-trend refinement into CURE. Using Qwen3-4B~\cite{yang2025qwen3technicalreport} trained on 800 CodeContests instances, we evaluate the resulting models on 239 held-out problems. Adaptive test selection improves unit-test validity from 83.7\% to 85.7\%, while reward-trend refinement achieves 86.3\%.

The main contributions of this paper are:

\begin{itemize}
    \item We introduce a \textbf{novel dense, test-level reward} that provides fine-grained feedback while accounting for regressions and token efficiency.

    \item We propose a \textbf{novel policy-conditioned test selection and dynamic refinement framework} that adapts reward-defining test suites throughout training.

    \item We evaluate the framework on \textbf{repository-level program repair}, showing that test selection improves token efficiency, while dynamic refinement achieves higher issue-resolution rates than the RL baseline.

    \item We extend adaptive test selection and refinement to \textbf{unit test generation}, demonstrating improvements in generated-test validity on CodeContests problems.
\end{itemize}

We make the code required to reproduce our results publicly available at \url{https://github.com/mohammad-abdollahi/swemaster_runpod/tree/test-refinement-agentic}.

\section{Related Work}
\label{sec:related_work}

\subsection{Repository-Level Issue Resolution}

Automated program repair has evolved from early approaches such as GenProg~\cite{legoues2012genprog} and Angelix~\cite{mechtaev2016angelix} to LLM-based agents that navigate repositories, modify code, and validate patches. SWE-bench~\cite{jimenez2024swebench} and SWE-bench Verified~\cite{swebenchverified2024} benchmark these capabilities, while SWE-agent~\cite{yang2024sweagent}, AutoCodeRover~\cite{zhang2024autocoderover}, and Agentless~\cite{xia2024agentless} introduce different approaches to automated repair. R2E-Gym~\cite{r2egym2025} and SWE-rebench~\cite{swerebench2025} further provide executable training environments with automated verification. However, these approaches rely on fixed test suites that do not adapt to the agent's evolving capabilities. Our work investigates dynamically adapting these test suites during training to improve reward quality.

\subsection{Reinforcement Learning for Code Generation and Repair}

RL with verifiable rewards (RLVR) has emerged as an effective approach for improving LLMs on coding tasks. Early methods, including CodeRL~\cite{le2022coderl}, PPOCoder~\cite{shojaee2023ppocoder}, and RLTF~\cite{liu2023rltf}, leverage execution feedback to improve code generation. More recently, Group Relative Policy Optimization (GRPO)~\cite{shao2024deepseekmath} has enabled policy optimization using relative rewards among sampled trajectories. For repository-level issue resolution, SWE-RL~\cite{wei2025swerl} uses continuous patch-similarity rewards, while SWE-Master~\cite{swemaster2025} and DeepSWE~\cite{deepswe2025} employ execution-based verification in agentic RL environments. Agent-RLVR~\cite{agentrlvr2025} mitigates sparse feedback by guiding unsuccessful trajectories, while LeDex~\cite{ledex2024} incorporates execution-verified debugging and explanations. SWE-RM~\cite{swerm2025} explores reward models as an alternative to unreliable execution feedback. However, execution-based RL still commonly relies on binary rewards that overlook partial progress and produce uninformative groups during policy optimization. In contrast, our approach introduces a dense reward that provides partial credit while accounting for regression tests.

\subsection{Test Quality and Automated Test Refinement}

The reliability of execution-based rewards depends on test suite quality, as incomplete or overly restrictive tests can produce incorrect reward signals~\cite{rajan2026audit,mitsuhashi2026tradeoffs}. Recent studies have explored improving test quality through automated generation and refinement. CURE~\cite{cure2025} and UTRL~\cite{utrl2025} employ co-evolutionary or adversarial training between code generators and test generators. MIST-RL~\cite{mistrl2026} incrementally constructs test suites using mutation-based rewards, while EvolveCoder~\cite{evolvecoder2026} and Code-A1~\cite{codea12026} improve test discrimination through iterative or adversarial verification. These approaches improve verification through test generation, adversarial training, or iterative refinement. Our approach instead focuses on adapting which tests contribute to training feedback and refining tests in response to the policy's progress. We investigate these mechanisms in repository-level program repair and unit test generation. CURE is one of the most established and widely adopted co-evolutionary RL frameworks, making it a suitable choice for evaluating the applicability of adaptive test selection and refinement within an existing training pipeline.

\subsection{Adaptive Test Selection and Curriculum Learning}

Test selection and prioritization have long been investigated in software testing to reduce execution costs while maintaining fault-detection effectiveness~\cite{yoo2012regression,rothermel2001prioritizing}. However, these techniques primarily target software testing efficiency and adequacy rather than improving reinforcement-learning feedback. In machine learning, curriculum learning~\cite{bengio2009curriculum} improves training by presenting examples according to their difficulty. RLVE~\cite{rlve2025} extends this idea to reinforcement learning by adapting the difficulty of verifiable environments to the evolving policy. Other approaches, such as DAPO~\cite{dapo2025} and GRESO~\cite{greso2025}, address uninformative training samples by filtering or avoiding rollout groups that are unlikely to contribute useful gradients. Unlike these approaches, which adjust training at the instance or prompt level, our method adapts the verification requirements \emph{within each training instance}. A policy-conditioned scheduler dynamically selects active tests, re-evaluates previously passed tests, and expands the active set when progress stalls. Combined with test refinement, this enables the test suite to respond to changes in the policy.

%% file: method.tex
\section{Methodology}
\label{sec:methodology}

This section presents our adaptive test selection and refinement framework for reinforcement learning in
program repair and unit test generation tasks. We first formulate the task and discuss the limitations of binary verification rewards. We then describe the proposed dense reward, policy-conditioned test selection, and dynamic test refinement mechanisms.

\subsection{Problem Formulation}
\label{sec:problem_formulation}

We consider two execution-verified software engineering
tasks: repository-level program repair and joint code
and unit test generation. In program repair, an agent
receives a repository containing a defect and a
natural-language issue description, and must generate
a patch that resolves the issue without introducing
regressions. In code and unit test generation, a model
generates candidate solutions and unit tests for a
given programming problem, with execution outcomes
providing feedback for reinforcement learning. For each training instance $i$, let $F_i$ denote the set of target tests used to evaluate generated code.
In program repair, $F_i$ consists of fail-to-pass
tests that must pass after applying a patch. In code
and unit test generation, the tests used to evaluate
generated solutions play an equivalent role, as both
provide execution-based feedback on code correctness.
We additionally denote by $P_i$ the pass-to-pass
regression tests in program repair. Since the code
and unit test generation task does not involve
repairing an existing implementation, we set
$P_i=\emptyset$ for this setting.

During training, the policy generates a trajectory
$\tau$, producing a code artifact that is evaluated
by an execution-based verifier. The verifier returns
a binary outcome $V_\tau(t)\in\{0,1\}$ for each
test $t$.

Existing RL approaches typically use a binary reward defined as

\begin{equation}
R_{\mathrm{bin}}(\tau) =
\prod_{t \in \mathcal{F}_i} V_{\tau}(t)
\cdot
\prod_{t \in \mathcal{P}_i} V_{\tau}(t).
\label{eq:binary_reward}
\end{equation}

A trajectory receives a reward of one only if its patch passes all required tests and zero otherwise. This formulation does not distinguish between partially successful patches and complete failures. When partially correct patches receive the same zero reward as completely incorrect patches, all trajectories in a group may receive identical rewards, resulting in zero advantages and no useful policy-gradient signal. Furthermore, fixed test suites may contain incomplete or overly restrictive assertions, causing the verifier to accept incorrect patches or reject valid ones. Our approach addresses these limitations by replacing binary verification with fine-grained rewards and dynamically adapting the tests used to compute them.

\subsection{Framework Overview}
\label{sec:framework_overview}

Our framework consists of three components:

\begin{enumerate}
    \item \textbf{Dense test-level reward:} Provides partial credit for resolved tests while penalizing regressions, when applicable, and excessive token consumption.
    
    \item \textbf{Adaptive test selection:} Dynamically selects which tests contribute to the reward based on the policy's progress.
    
    \item \textbf{Dynamic test refinement:} Identifies and refines tests on which the policy repeatedly fails to make progress.
\end{enumerate}

The framework operates within the verification
and reward computation process. At each RL step,
the policy generates candidate outputs, which are
evaluated against the currently selected tests.
The selection mechanism then updates test states,
while the refinement mechanism may modify tests
associated with stalled progress. These updates
take effect in subsequent training steps. The mechanisms are designed to adapt verification
feedback without changing the underlying policy
optimization algorithm or task environment.
Their task-specific application depends on the
available tests and execution feedback.

\subsection{Dense Test-Level Reward}
\label{sec:dense_reward}

To provide more informative feedback for generated code, we use a dense reward that combines
test-level correctness, regression prevention, and token efficiency. Let $A_i^{(s)}\subseteq F_i$ denote the active target tests selected for instance $i$ at RL
step $s$. Let $F_\tau^{\mathrm{passed}}$ denote
the target tests passed by the generated code,
and $P_\tau^{\mathrm{broken}}$ denote the regression
tests broken by the generated code, when applicable.

We define the reward as

\begin{equation}
\begin{aligned}
R_{\mathrm{ATS}}(\tau)
={}& w_s
\frac{|F_\tau^{\mathrm{passed}}\cap A_i^{(s)}|}
{|A_i^{(s)}|}\\
&-w_r\,\mathrm{Reg}(\tau,P_i)\\
&-\lambda\min\left(
\frac{n_{\mathrm{tok}}(\tau)}{T_{\mathrm{ref}}},c
\right),
\end{aligned}
\label{eq:dense_reward}
\end{equation}

where

\begin{equation}
\mathrm{Reg}(\tau,P_i)=
\begin{cases}
\frac{|P_\tau^{\mathrm{broken}}|}{|P_i|},
& |P_i|>0,\\
0, & |P_i|=0.
\end{cases}
\end{equation}

The first term assigns partial credit proportional
to the fraction of active tests passed, allowing
the optimizer to distinguish trajectories that
receive the same binary verdict. The second term
penalizes regressions, while the final term
penalizes token consumption, normalized by
$T_{\mathrm{ref}}$, with $\lambda$ controlling its
weight and $c$ bounding its maximum penalty. The weights $w_s$ and $w_r$ control the contributions
of test correctness and regression prevention,
respectively. For program repair, both terms are
considered. For code and unit test generation,
regression tests are not applicable, and we set
$w_r=0$. Thus, the reward reduces to test-level
correctness and token efficiency. In the unit test generation task, the
test-generation policy is additionally optimized
using task-specific rewards that measure the
validity and discriminative ability of generated
tests, as in CURE. Our adaptive mechanisms operate
on the verification feedback used by the training
framework, while retaining the corresponding
task-specific reward formulation. The active test set in Eq.~\ref{eq:dense_reward}
is determined by the adaptive selection mechanism
described next.

\subsection{Policy-Conditioned Test Selection}
\label{sec:test_selection}

Rather than evaluating every generated code artifact against a fixed set of tests, we maintain a dynamic subset of tests for each training instance. The selection mechanism assigns each test to one of three states:

\begin{itemize}
    \item \textbf{Active:} Tests executed during validation and included in reward computation.
    
    \item \textbf{Pool:} Tests temporarily excluded from validation and scoring but available for future selection.
    
    \item \textbf{Cooldown:} Previously passed tests temporarily removed from scoring and periodically re-evaluated to detect failures.
\end{itemize}

At the end of each RL step in which an instance is sampled, the scheduler updates its test states based on the generated trajectories. Active tests that are successfully passed enter cooldown. After a fixed cooldown period, they are re-evaluated and returned to the pool if they remain passing, or reactivated if they fail. Each active test also maintains a stall counter that tracks consecutive RL steps without successful resolution. When a test remains unsolved for $k$ consecutive steps, the scheduler promotes additional tests from the pool into the active set. We refer to this operation as \emph{stall expansion}.

The number of active tests is constrained by configurable lower and upper bounds, $m_{\mathrm{init}}$ and $m_{\max}$, to maintain informative feedback while limiting verification costs. These transitions allow the selection mechanism to adjust the reward criterion as the policy improves, while periodically checking previously resolved tests for regressions. Unlike conventional curriculum learning, which changes the difficulty of training by selecting different instances, our approach adapts the verification requirements within each instance.

\subsection{Dynamic Test Refinement}
\label{sec:test_refinement}

Test selection improves the allocation of verification effort but cannot directly address defective or insufficiently discriminative tests. To address this limitation, we introduce a refinement mechanism that modifies tests on which the policy fails to improve for several consecutive steps.

\subsubsection{Refinement Procedure}

Refinement is performed in waves triggered by changes in training reward. When a wave is initiated, active tests that have remained unsolved beyond a predefined threshold are selected for refinement. For each selected test, an LLM-based refiner receives the task description, the original test, and unsuccessful trajectories produced by the current policy, together with task-specific context. For program repair, this context includes the reference patch and access to the buggy repository.
For code and unit test generation, the refiner instead uses the programming problem and execution feedback from generated code and test candidates. The refiner has read and execution access to the buggy repository, allowing it to inspect relevant code and execute candidate tests. To avoid supplying redundant examples, we apply a diversity filter to the unsuccessful trajectories. Each trajectory is normalized by removing volatile information, such as temporary paths, timestamps, and line numbers. Trajectories are then selected based on pairwise similarity to retain distinct failure patterns. Using this information, the refiner either rewrites the original test or decomposes it into smaller tests, each targeting a specific aspect of the expected behavior.

\subsubsection{Validation of Refined Tests}

Generated tests are not immediately incorporated
into training. Instead, candidate tests are
validated using the verification information
available for the corresponding task. For program repair, each candidate is independently
validated in an isolated container against two conditions:
\begin{enumerate}
    \item It must fail on the original buggy repository with a genuine assertion failure.
    
    \item It must pass after applying the reference patch.
\end{enumerate}

The first condition ensures that the test detects
the original defects. The second checks
that the test is consistent with the intended
repair, reducing the risk of introducing
false-negative verification signals. For code and unit test generation, where a buggy
repository and reference patch are unavailable,
test validation relies on task-specific execution
feedback. Only tests satisfying the corresponding
validation criteria are retained. Otherwise, the original tests are preserved. Validated tests replace the corresponding original tests in the active set and target test collection, taking effect from the next RL step.
\input{results/figure1}
\subsubsection{Refinement Trigger Strategies}

We investigate two strategies for determining when refinement should occur:

\begin{itemize}
    \item \textbf{Reward-band trigger:}
    Initiates refinement when the average training reward remains within a predefined tolerance
    $\epsilon_b$ around a target reward level $r_b$ for consecutive RL steps, indicating
    a plateau in partial progress.

    \item \textbf{Reward-trend trigger:}
    Monitors the average training reward over a sliding window of $h$ RL steps and initiates
    refinement when the reward trend becomes flat or decreases.
\end{itemize}

The reward-band strategy responds to stagnation at a predefined reward level, whereas the reward-trend strategy can detect stalled progress regardless of the current reward magnitude. Comparing these strategies allows us to investigate how the timing of refinement affects training performance.

\section{Experimental Setup}
\label{sec:experimental_setup}

\subsection{Datasets}

\subsubsection{Program Repair Task}
We construct the training dataset using SWE-rebench~\cite{swerebench2025} and SWE-Gym~\cite{pan2024swegym}, two collections of repository-level issue-resolution tasks with executable verification environments. The training set contains 800 instances spanning 706 distinct repositories, including 700 instances from SWE-rebench and 100 from SWE-Gym. Each instance must contain at least one fail-to-pass test, one pass-to-pass test, an available reference patch, and a runnable container environment. To maintain dataset quality, we filter SWE-rebench instances based on issue specification and test validity, and construct a difficulty distribution of 25\% easy, 50\% medium, and 25\% hard instances. We additionally restrict reference patches to at most three modified files and issue descriptions to between 200 and 10,000 characters. For held-out evaluation, we use SWE-bench Verified~\cite{swebenchverified2024}, containing 500 instances across 12 repositories. To prevent repository overlap between training and evaluation, all repositories appearing in SWE-bench Verified are excluded from training. Importantly, held-out evaluation uses only the original, never-refined test suites. This ensures that performance improvements are measured independently of any test modifications introduced during training.

\subsubsection{Unit Test Generation Task}
 To investigate the applicability of our framework to unit test generation, we additionally conduct experiments on CodeContests~\cite{doi:10.1126/science.abq1158}. We use 800 programming problems for reinforcement learning and a separate held-out set of 239 problems for evaluation.

\subsection{Training Configuration}

We use eight NVIDIA H100 GPUs for fine-tuning.

\subsubsection{Program Repair Task}
We use a 4B-parameter model initialized from the SWE-Master supervised checkpoint~\cite{swemaster2025}. We use GRPO with a leave-one-out reward baseline and train each configuration for 200 optimizer steps. Each training step samples 16 instances, with four trajectories generated per instance, resulting in 64 rollouts per step and 12,800 rollouts per experimental condition. Our implementation builds on SWE-Master, modifying the reward calculation and test-selection and refinement mechanisms. The model initialization, optimization algorithm, agent scaffold, prompts, and verifier execution pipeline remain unchanged across all five training configurations.

\subsubsection{Unit Test Generation Task}
For this experiment, we use Qwen3-4B in thinking mode with full-parameter reinforcement learning. At each training step, we randomly sample 50 CodeContests problems and generate eight code solutions and eight unit tests per problem, using a sampling temperature of 1.0. We set the generation budget to 10,000 tokens and the context window to 14,000 tokens. We use 50 optimizer steps for this task.

\input{results/figure2}

\subsection{Training Setup}

For repository-level program repair, we compare five training configurations:

\begin{enumerate}
    \item \textbf{SWE-Master RL:} The original reinforcement-learning baseline using a binary verification reward.
    
    \item \textbf{RL with Test Selection:} Uses the dense reward and adaptive test selection without refinement.
    
    \item \textbf{RL with Predefined Tests:} Uses the dense reward and test selection, but performs refinement offline before training and keeps the refined test suites fixed.
    
    \item \textbf{RL with Dynamic Test Refinement (Reward Band):} Applies the full framework with refinement triggered by the reward-band criterion.
    
    \item \textbf{RL with Dynamic Test Refinement (Reward Trend):} Applies the full framework with refinement triggered by stagnation in the reward trend.
\end{enumerate}

All configurations use the same training instances, initial checkpoint, and number of optimization steps. Comparing offline and dynamic refinement isolates the effect of adapting tests during training, while comparing the two dynamic configurations evaluates the influence of refinement timing.

For code and unit test generation, we compare three configurations: (1) the baseline training framework (CURE), (2) Baseline with adaptive test selection, and (3) Baseline with dynamic test refinement using the reward-trend trigger. We focus on these two adaptations to investigate whether their benefits extend to unit test generation.

\subsection{Evaluation Metrics}

\subsubsection{Program Repair Task}
We evaluate our approach along three dimensions for this task. First, we measure \textbf{test quality} using mutation score, line coverage, and branch coverage, comparing original and refined tests independently of the training policy. Second, we analyze \textbf{training performance} using the solve rate across optimizer steps, computed against the complete fail-to-pass test set rather than only the selected active subset. Third, we assess \textbf{held-out performance} on SWE-bench Verified using issue resolve rate and median token consumption on successfully resolved instances.

\subsubsection{Unit Test Generation Task}
For this task, we evaluate unit-test validity on the held-out CodeContests dataset. Validity measures the proportion of generated tests whose expected outputs agree with those of a reference solution for the corresponding programming problem.

%% file: results/figure1.tex
\begin{figure*}[t]
    \centering
    \begin{subfigure}[b]{0.32\textwidth}
        \centering
        \includegraphics[width=\linewidth]{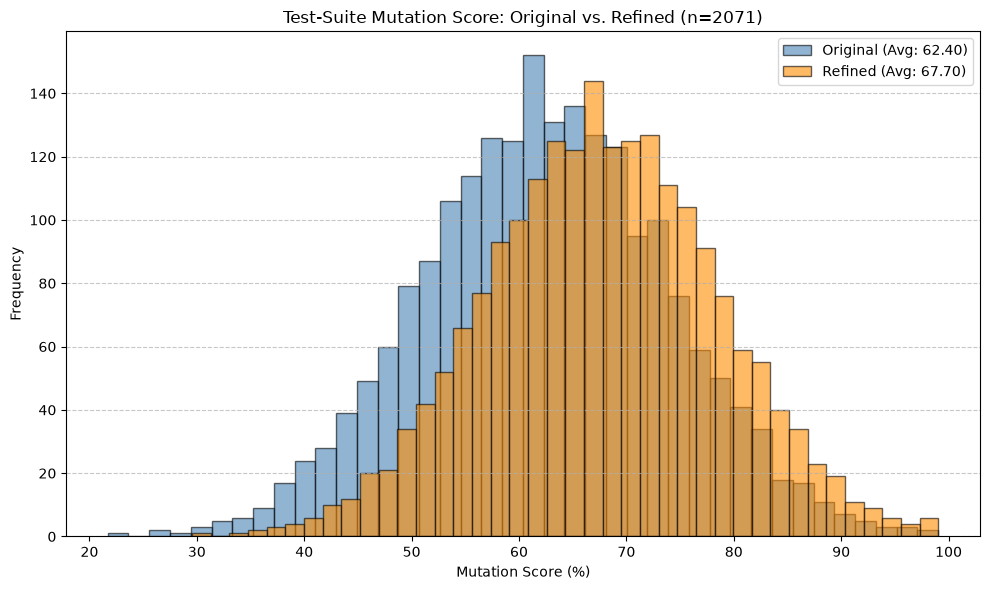}
        \caption{Mutation score.}
        \label{fig:mutation_dist}
    \end{subfigure}\hfill
    \begin{subfigure}[b]{0.32\textwidth}
        \centering
        \includegraphics[width=\linewidth]{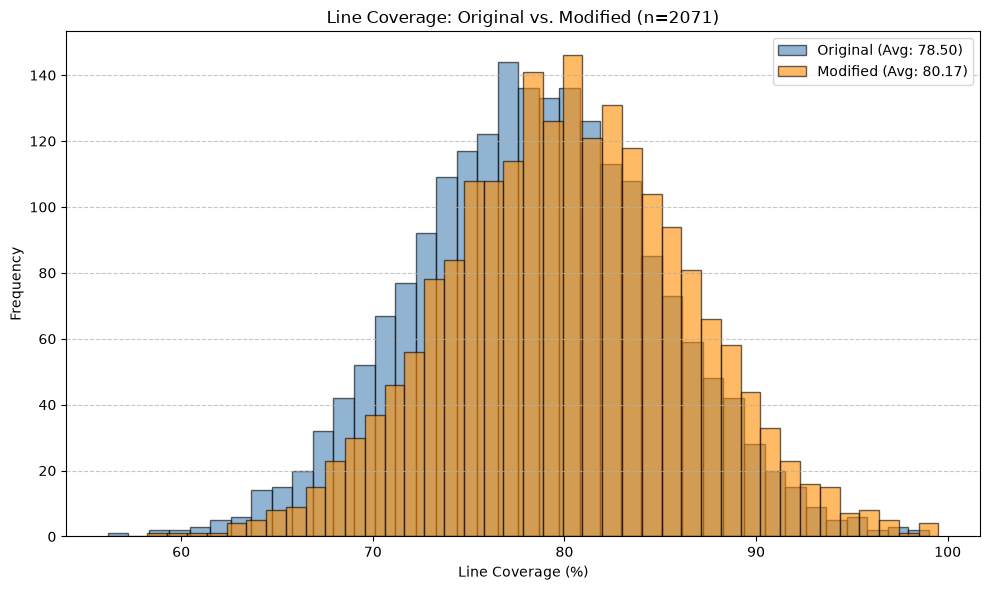}
        \caption{Line coverage.}
        \label{fig:line_dist}
    \end{subfigure}\hfill
    \begin{subfigure}[b]{0.32\textwidth}
        \centering
        \includegraphics[width=\linewidth]{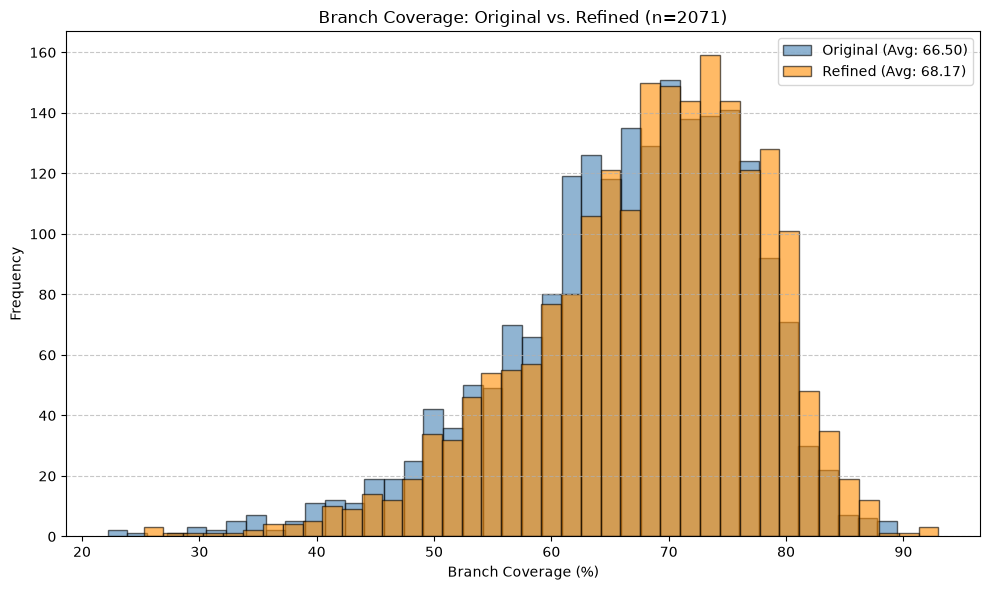}
        \caption{Branch coverage.}
        \label{fig:branch_dist}
    \end{subfigure}
    \caption{Quality of the 2,071 tests before and after refinement: (a) mutation score, (b) line coverage, and (c) branch coverage.}
    \label{fig:refinement_quality}
    \vspace{-8pt}
\end{figure*}

%% file: results/figure2.tex
\begin{figure*}[t]
    \centering
    \begin{subfigure}[b]{0.32\textwidth}
        \centering
        \includegraphics[width=\linewidth]{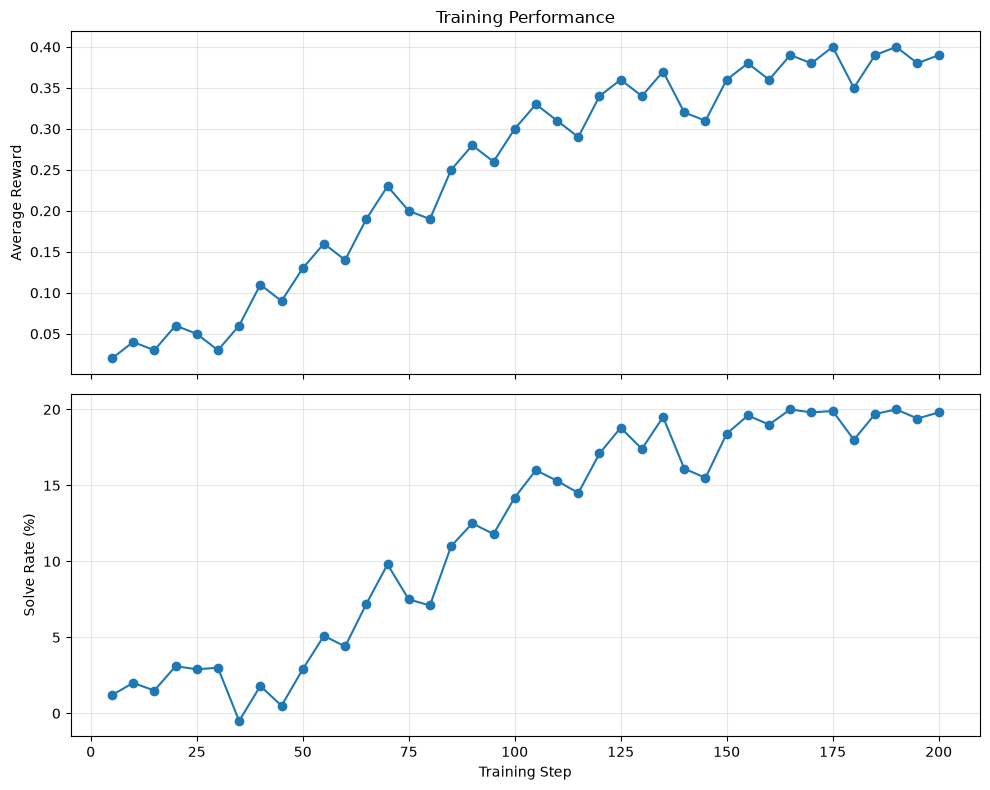}
        \caption{SWE-Master RL.}
        \label{fig:baseline_curve}
    \end{subfigure}\hfill
    \begin{subfigure}[b]{0.32\textwidth}
        \centering
        \includegraphics[width=\linewidth]{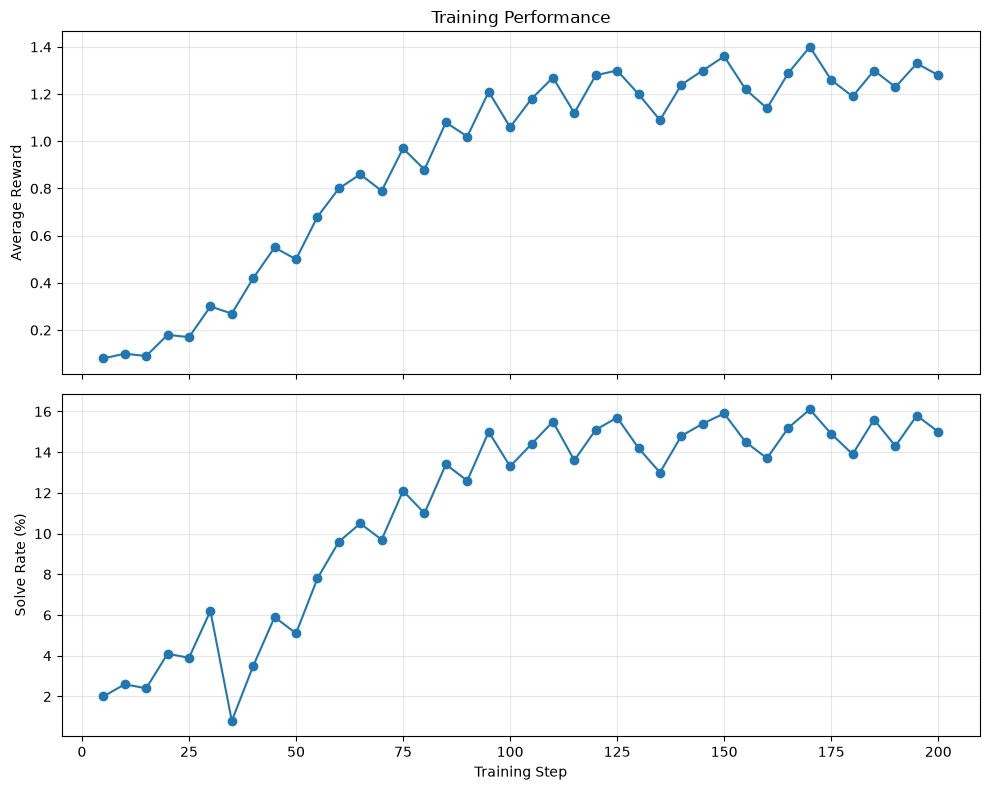}
        \caption{Test selection.}
        \label{fig:selection_curve}
    \end{subfigure}\hfill
    \begin{subfigure}[b]{0.32\textwidth}
        \centering
        \includegraphics[width=\linewidth]{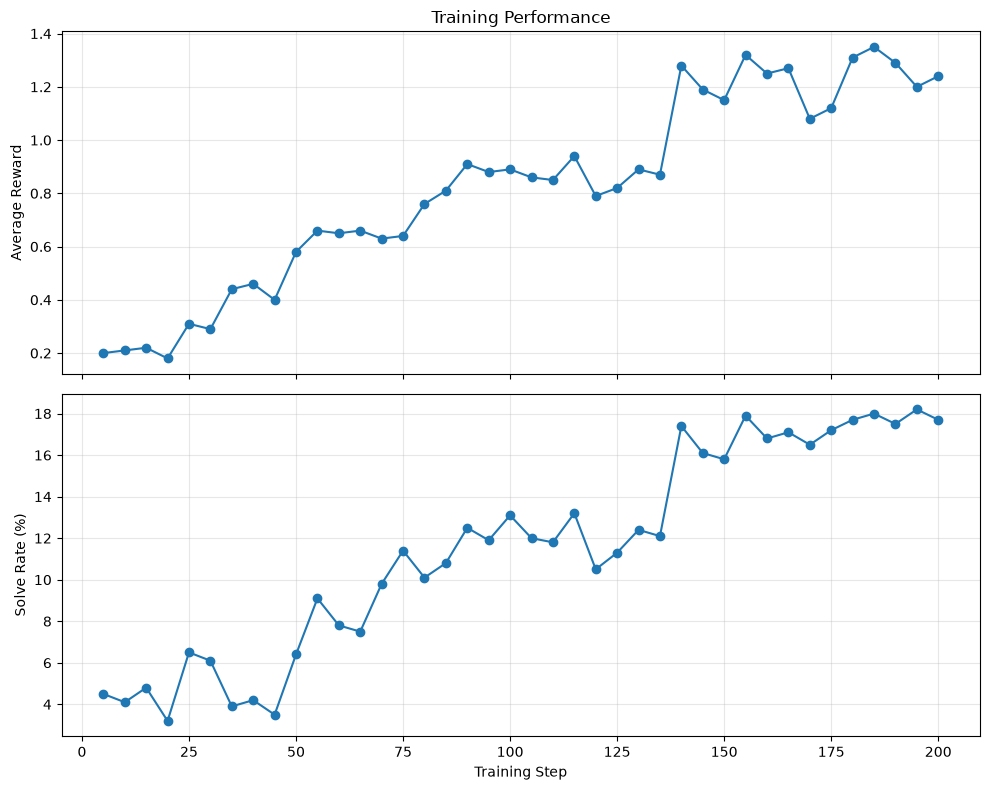}
        \caption{Predefined tests.}
        \label{fig:predefined_curve}
    \end{subfigure}

    \par\smallskip

    \begin{subfigure}[b]{0.32\textwidth}
        \centering
        \includegraphics[width=\linewidth]{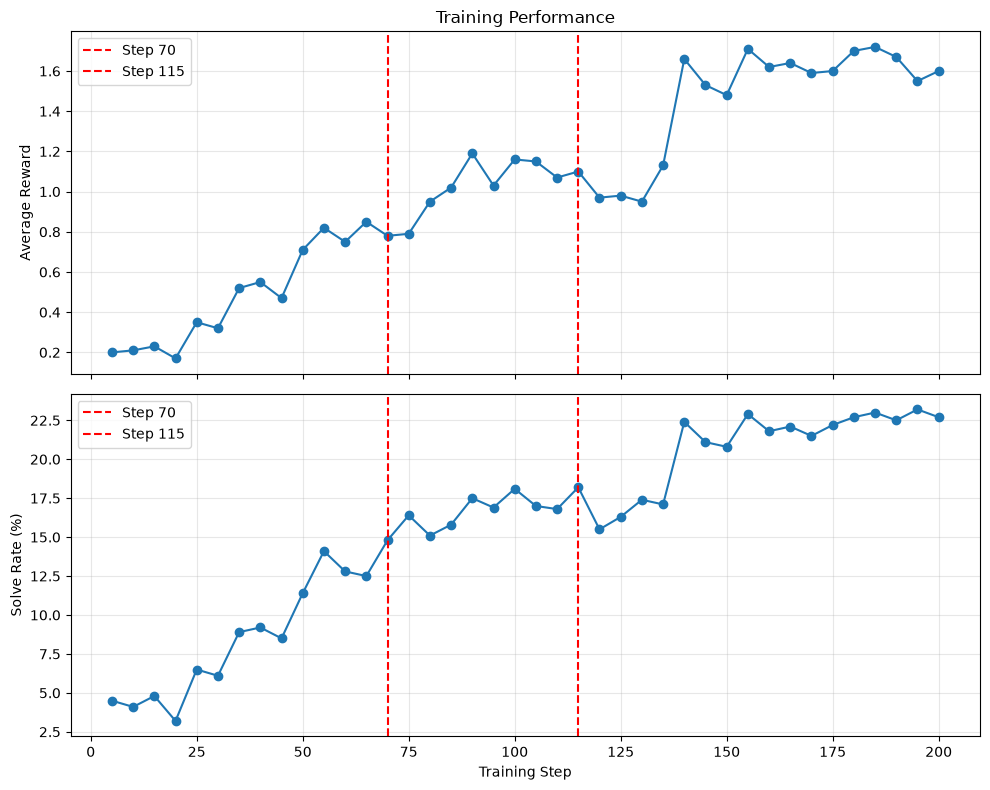}
        \caption{Reward-band refinement.}
        \label{fig:dynamic_curve}
    \end{subfigure}
    \hspace{0.02\textwidth}
    \begin{subfigure}[b]{0.32\textwidth}
        \centering
        \includegraphics[width=\linewidth]{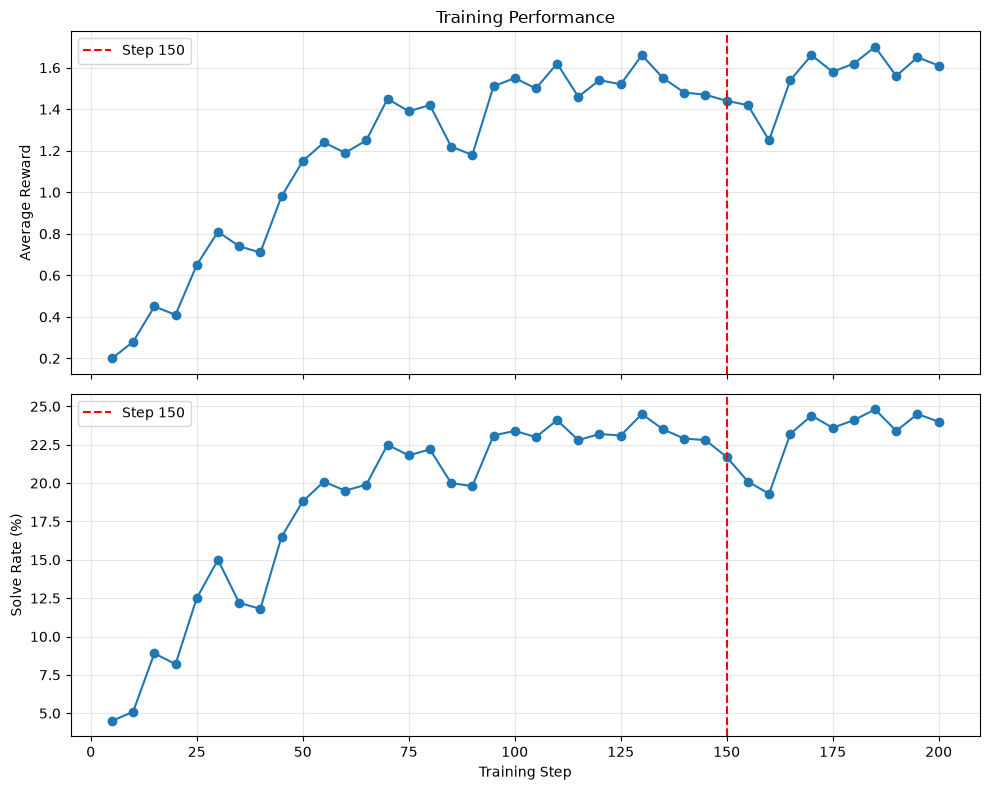}
        \caption{Reward-trend refinement.}
        \label{fig:dynamic_trend_curve}
    \end{subfigure}

    \caption{Training dynamics across 200 optimizer steps for five configurations: (a) binary-reward baseline, (b) test selection, (c) predefined tests, (d) reward-band dynamic refinement, and (e) reward-trend dynamic refinement. Each panel shows average training reward (top) and solve rate (bottom). Dashed lines indicate refinement waves.}
    \label{fig:training_dynamics}
    \vspace{-8pt}
\end{figure*}

%% file: results/results.tex
\begin{table}[t]
\centering
\caption{Held-out evaluation on SWE-bench Verified using original test suites. Best values are shown in bold.}
\label{tab:heldout_results}
\vspace{-5pt}
\scriptsize
\setlength{\tabcolsep}{3pt}
\renewcommand{\arraystretch}{1.10}
\begin{tabular*}{\columnwidth}{
@{\extracolsep{\fill}}lcc@{}
}
\toprule
\textbf{Model} & \textbf{Resolve (\%)} & \textbf{Median Tokens} \\
\midrule
SWE-Master 4B-SFT & 25.4 & 18,754 \\
SWE-Master 4B-RL & 27.2 & 18,849 \\
RL with Test Selection & 26.4 & \textbf{18,113} \\
RL with Predefined Tests & 26.8 & 18,843 \\
Dynamic Refinement (Reward Band) & 27.8 & 18,458 \\
Dynamic Refinement (Reward Trend) & \textbf{28.2} & 18,493 \\
\bottomrule
\end{tabular*}
\vspace{-8pt}
\end{table}


\section{Results}
\label{sec:results}

\subsection{Effectiveness of Test Refinement}
\label{sec:refinement_results}

We evaluate 2,071 tests before and after refinement using three policy-independent metrics: mutation score, line coverage, and branch coverage. Figure~\ref{fig:refinement_quality} compares the corresponding distributions. As shown in Fig.~\ref{fig:refinement_quality}\subref{fig:mutation_dist}, the \textbf{mean mutation score increases from 62.4\% to 67.7\%}, an improvement of 5.3 percentage points. The distribution shifts toward higher scores, with fewer tests scoring below 55\%. Mean line coverage increases from 78.5\% to 80.2\% (Fig.~\ref{fig:refinement_quality}\subref{fig:line_dist}), while branch coverage increases from 66.5\% to 68.2\% (Fig.~\ref{fig:refinement_quality}\subref{fig:branch_dist}), both improving by approximately 1.7 percentage points. The larger improvement in mutation score suggests that refinement primarily enhances the ability of tests to distinguish correct and incorrect implementations rather than substantially increasing code coverage. These improvements are measured independently of the training policy.

\begin{table}[t]
\centering
\caption{Test validity on held-out
CodeContests instances.}
\label{tab:codecontests_results}
\small
\setlength{\tabcolsep}{5pt}
\begin{tabular}{lc}
\toprule
\textbf{Training Configuration} &
\textbf{Validity (\%)} \\
\midrule
Baseline & 83.7 \\
Dynamic Refinement (Reward Trend) & \textbf{86.3} \\
RL with Test Selection & 85.7 \\
\bottomrule
\end{tabular}
\end{table}

\subsection{Training Performance and Convergence}
\label{sec:training_results}

Figure~\ref{fig:training_dynamics} compares the five configurations over 200 optimizer steps. Each panel reports average training reward and solve rate. Since the reward functions differ in scale, we compare configurations using solve rate, measured against the complete fail-to-pass test set.

\textbf{Dense rewards and test selection.}
The \textbf{binary-reward baseline (Fig.~\ref{fig:training_dynamics}\subref{fig:baseline_curve}) remains below a 5\% solve rate during its first 45 steps}, whereas dense-reward configurations improve earlier. This behavior is consistent with the limitations of binary rewards, which assign identical scores to unsuccessful trajectories and provide no useful gradient when all rollouts in a group fail.
In contrast, dense rewards distinguish partial progress among unsuccessful patches, enabling more informative policy updates during early training. However, test selection alone (Fig.~\ref{fig:training_dynamics}\subref{fig:selection_curve}) reaches 15\% around step 100 and finishes near 15\%, below the baseline's terminal 19.8\%. Thus, earlier learning does not necessarily translate into better final performance.

\textbf{Dynamic test refinement.}
Both dynamic configurations achieve higher terminal solve rates (Figs.~\ref{fig:training_dynamics}\subref{fig:dynamic_curve} and~\ref{fig:training_dynamics}\subref{fig:dynamic_trend_curve}). The reward-band trigger reaches 15\% around step 70 and finishes at approximately 22.7\%, with refinement waves at steps 70 and 115. The reward-trend trigger performs best, reaching 15\% by step 30 and 20\% by step 55, compared with approximately step 100 for the baseline to reach 15\%. Following the refinement wave at step 150, the solve rate temporarily drops from 21.7\% to 19.3\% before recovering to approximately 24.0\%, exceeding the baseline by 4.2 percentage points. This temporary decline may reflect changes in the evaluated tests rather than a deterioration in policy performance, as newly refined tests can introduce more challenging verification requirements. The difference between the two strategies lies in when refinement is initiated. The reward-band trigger requires the reward to remain near a predefined level, whereas the reward-trend trigger detects stagnation regardless of the current reward magnitude. This allows the latter to respond to stalled progress without relying on a fixed reward threshold.

\textbf{Offline versus dynamic refinement.}
The predefined-tests configuration (Fig.~\ref{fig:training_dynamics}\subref{fig:predefined_curve}) finishes at approximately 17.7\%, despite using refined tests from the beginning. Both dynamic configurations outperform it by 5--6 percentage points, highlighting the value of refining tests based on the evolving policy rather than only before training. However, the predefined configuration uses different fail-to-pass sets from the outset, which limits direct comparisons of its training solve rate with the binary baseline.

Overall, \textbf{the dynamic refinement configurations achieve higher terminal training solve rates}, with reward-trend triggering producing the strongest results. However, substantial differences between configurations emerge before the first refinement waves, when their training procedures are nominally identical. Therefore, these early differences cannot be attributed to test refinement and may reflect stochastic variation across training runs. Consequently, these results provide preliminary evidence of the benefits of dynamic refinement, while the held-out evaluation offers a more consistent basis for comparing issue-resolution performance.

\subsection{Held-Out Evaluation on SWE-bench Verified}
\label{sec:heldout_results}

We evaluate all configurations on 500 SWE-bench Verified instances using the original, never-refined test suites. Table~\ref{tab:heldout_results} reports resolve rate and median token consumption on successfully resolved instances.

\textbf{Issue resolution.}
\textbf{Dynamic refinement achieves the highest resolve rates, with 28.2\% for reward-trend triggering and 27.8\% for reward-band triggering}. The reward-trend configuration exceeds the supervised checkpoint (25.4\%) by 2.8 percentage points and the binary-reward RL baseline (27.2\%) by 1.0 percentage point. In contrast, test selection (26.4\%) and offline refinement (26.8\%) remain below the RL baseline.

\textbf{Token efficiency.}
Test selection achieves the lowest median token consumption at 18,113 tokens, a 3.9\% reduction compared with the RL baseline's 18,849 tokens. The reward-band and reward-trend configurations reduce token consumption by 2.1\% and 1.9\%, respectively, while offline refinement provides negligible savings.

These results suggest that \textbf{dense rewards and test selection contribute to efficiency, while dynamic refinement further improves issue resolution}. The reward-trend configuration achieves the highest resolve rate with lower token consumption than the RL baseline.

\subsection{Unit Test Generation on CodeContests}
To evaluate the applicability of our framework beyond
repository-level program repair, we integrate adaptive
test selection and reward-trend refinement into CURE
and evaluate their effectiveness on 239 held-out
CodeContests instances. Table~\ref{tab:codecontests_results}
reports the unit-test validity of the three configurations. Both adaptive configurations improve unit-test validity
over the baseline, which achieves 83.7\%. Test selection
increases validity to 85.7\%, an improvement of 2.0
percentage points, while reward-trend refinement
achieves the best result at 86.3\%, improving the
baseline by 2.6 percentage points.

Although the two tasks employ different reward formulations and
evaluation metrics, the improvements in both settings
suggest that adaptive test selection and refinement
can benefit reinforcement learning beyond repository-level program repair.

%% file: conclusion.tex
\section{Threats to Validity}

Our study has several limitations. First, although we compare five training configurations, we do not isolate the dense reward from adaptive test selection. Furthermore, experiments use the same number of optimizer steps rather than equal computational budgets, and refinement trigger strategies are evaluated with fixed hyperparameters. Second, all experiments use a single training run with a 4B-parameter model, limiting conclusions about statistical robustness and generalizability to larger models. The improvements on SWE-bench Verified are modest and have not been established as statistically significant. Third, refined tests are validated against the buggy repository and reference patch, but repeated execution to detect flaky behavior is not performed. Finally, test selection relies on the current policy's performance, which may prioritize tests that are difficult for incidental reasons rather than those that best assess correctness. Future work will investigate policy-independent test quality criteria and more extensive evaluations to address these limitations.

\section{Conclusion and Future Work}

We presented an adaptive test selection and refinement
framework for improving reinforcement learning through
dynamic verification feedback. In repository-level program
repair, our approach improves test quality and training
efficiency, achieving a 28.2\% resolve rate on SWE-bench
Verified compared with 27.2\% for the RL baseline.
Extending the framework to code and unit test generation
further improves test validity on CodeContests from
83.7\% to 86.3\%. These results demonstrate the potential
of adaptive verification across two different SE
reinforcement learning tasks. Future work will investigate more reliable and efficient test refinement strategies, particularly adaptive refinement triggers and test quality validation, while evaluating the framework across larger models and more diverse software engineering tasks.